\pdfoutput=1
\documentclass[11pt]{article}

\usepackage[margin=1in]{geometry}
\usepackage[T1]{fontenc}
\usepackage{newtxtext,newtxmath}
\usepackage{microtype}
\usepackage{amsmath}
\usepackage{graphicx}
\usepackage{booktabs}
\usepackage{multirow}
\usepackage{array}
\usepackage{tabularx}
\usepackage{xcolor}
\usepackage{siunitx}
\usepackage{caption}
\usepackage{subcaption}
\usepackage{enumitem}
\usepackage{placeins}
\usepackage{tikz}
\usetikzlibrary{arrows.meta,positioning,calc,fit,backgrounds,shapes.geometric}
\usepackage[numbers,sort&compress]{natbib}
\usepackage[colorlinks=true,linkcolor=blue!60!black,citecolor=blue!60!black,urlcolor=blue!60!black]{hyperref}
\usepackage[capitalise,noabbrev]{cleveref}

\crefname{sisection}{Section}{Sections}
\Crefname{sisection}{Section}{Sections}
\crefname{sitable}{Table}{Tables}
\Crefname{sitable}{Table}{Tables}
\crefname{sifigure}{Figure}{Figures}
\Crefname{sifigure}{Figure}{Figures}
\crefname{siequation}{Equation}{Equations}
\Crefname{siequation}{Equation}{Equations}
\newcommand{\beginsupplement}{%
  \clearpage
  \setcounter{section}{0}%
  \setcounter{subsection}{0}%
  \setcounter{table}{0}%
  \setcounter{figure}{0}%
  \setcounter{equation}{0}%
  \renewcommand{\thesection}{S\arabic{section}}%
  \renewcommand{\theHsection}{S\arabic{section}}%
  \renewcommand{\thetable}{S\arabic{table}}%
  \renewcommand{\theHtable}{S\arabic{table}}%
  \renewcommand{\thefigure}{S\arabic{figure}}%
  \renewcommand{\theHfigure}{S\arabic{figure}}%
  \renewcommand{\theequation}{S\arabic{equation}}%
  \renewcommand{\theHequation}{S\arabic{equation}}%
  \crefalias{section}{sisection}%
  \crefalias{table}{sitable}%
  \crefalias{figure}{sifigure}%
  \crefalias{equation}{siequation}%
}

\setlist{nosep,leftmargin=*}

\newcommand{\name}{SEM-FASTGym}
\newcommand{\STOP}{\textsc{stop}}

\title{\name: Dataset and Reinforcement Learning Agent for Focus and Astigmatism Correction in Scanning Electron Microscopy}

\author{
Kevin Zhang\textsuperscript{1},\enspace
Magnus Ma\textsuperscript{1},\enspace
Luke Menezes\textsuperscript{1},\enspace
Yutong Liu\textsuperscript{1,3},\enspace
Yin Zhu\textsuperscript{1,3},
\\[4pt]
Masha Stanko\textsuperscript{1},\enspace
Zhi Yi Wang\textsuperscript{1},\enspace
Dian Yu\textsuperscript{1},\enspace
Jingyan Zhang\textsuperscript{1,2},\enspace
Yang Bai\textsuperscript{2},
\\[4pt]
Jane Howe\textsuperscript{1,*},\enspace
Jason Hattrick-Simpers\textsuperscript{1,2,3,*}
\\[6pt]
\small \textsuperscript{1}Department of Materials Science and Engineering, University of Toronto, Toronto, ON, Canada \\
\small \textsuperscript{2}Acceleration Consortium, Toronto, ON, Canada \\
\small \textsuperscript{3}The Alliance for AI-Accelerated Materials Discovery (A3MD), Toronto, ON, Canada \\
\small \textsuperscript{*}Corresponding authors
}

\date{}

\begin{document}
\maketitle

\begin{abstract}
Self-driving laboratories (SDLs) produce materials in large batches and require fast, automated characterization to match their high throughput. Scanning electron microscopy (SEM) is a popular and fundamental technique for surface morphology analysis, making autonomous SEM an attractive solution for high-throughput characterization. However, because focus and astigmatism must be tuned before every micrograph capture, autonomous SEM depends on reliable autofocus and automated stigmator correction (autostig).
Existing autofocus and autostig methods are largely calibrated on reference standard specimens or developed in simulation, and the only public SEM aberration dataset consists of isolated image pairs that cannot support the training or benchmarking of sequential, closed-loop controllers. This work introduces \name{} (\textbf{F}ocus and \textbf{AST}igmation \textbf{Gym}), the first publicly available SEM dataset that exhaustively samples the focus and stigmation parameter space around expert-tuned optimal settings across diverse real specimens. Eleven autofocus and autostig methods across classical, spectral, model-based, Bayesian, and supervised families are benchmarked using \name{}. A proposed lightweight reinforcement learning (RL) agent outperforms all benchmarked methods across diverse morphologies and magnifications, especially under tight step budgets, while remaining close to the optimum when it fails. The dataset, environment, and benchmark are publicly released to support open development of autonomous microscope control.
\end{abstract}

\section{Introduction}
\label{sec:intro}

Self-driving laboratories (SDLs) integrate automated synthesis, characterization, and machine-learning-driven decision making into closed-loop workflows for materials discovery~\citep{tom2024sdl,abolhasani2023rise}. SDLs capable of synthesizing materials in large batches will require automated characterization to match their high throughput. Scanning electron microscopy (SEM) is a popular and fundamental technique for material surface characterization, with autonomous SEM being able to reduce manual labour and standardize data collection. However, autonomous SEM is only made possible by the ability to automate its critical steps to ensure the quality of the data captured. In SEM, focus and the stigmators must be tuned to capture a sharp, in-focus, and non-stretched micrograph. Since focus and astigmatism shift with specimen height, working distance, and optical and beam conditions, they must be corrected before capturing micrographs at a new coordinate, making this correction one of the most time-consuming steps in manual or automated operation.

Robust and fast autofocus and automated stigmator correction (autostig) that generalize across a diverse set of specimens are a prerequisite for autonomous SEM. Samples produced by SDLs could span a wide range of materials and visually diverse morphologies with features of various aspect ratios, textures, depths, and contrasts. While the Hitachi SU7000 field-emission SEM (FE-SEM) used in this work provides reliable autofocus at low magnification, it lacks robust high-magnification autofocus and autostig, like many other SEMs from various vendors~\citep{schubert2024deepfocus,guinan2025mind,cleeve2023openfibsem}. Existing autofocus and autostig methods perform well on standard or expected specimens, yet their generalization across diverse morphologies is difficult to assess without a reliable benchmark. Classical approaches sweep each control to maximize a sharpness measure~\citep{erasmus1982,batten2000,rudnaya2011autofocus,harada2017} or infer astigmatism from the shape of the image Fourier spectrum using hand-tuned thresholds~\citep{ong1997robust,ogasawara1999,lu2018simplified,holburn2023}. Model-based estimators such as MAPFoSt~\citep{binding2013mapfost} infer focus and astigmatism from a pair of images at a known defocus offset, and Cho et al.\ estimate the beam kernel by blind deconvolution of a focus sweep~\citep{cho2024beam}, though these methods require instrument-specific optical and stigmator calibration in advance. Learned and Bayesian optimization methods have also been explored for transmission electron microscopy (TEM), often relying on simulated Ronchigrams or digital twins~\citep{asimov2024d12,pattison2025beacon,vanhulst2025calibration,vanhulst2026vaeem}, where the gap between simulated and physical images remains a key challenge. In SEM, supervised approaches have been used to tune focus alone~\citep{yang2020robust,lee2021dual}, while DeepFocus~\citep{schubert2024deepfocus}, a learned focus- and stigmation-tuning neural network trained on biological tissue sections and evaluated on tin-on-carbon calibration standards, computes focus and stigmator corrections from a defocus image pair. Because evaluation across these methods typically consists of a small number of trajectories on a live instrument that cannot be reproduced by other groups or reused for direct comparison~\citep{spurgeon2021,kalinin2023stem,pratiush2025hackathon}, or because these methods are developed and tested entirely on simulated data, how these methods compare across diverse, real-world specimens remains largely unexplored.

It is difficult to determine the direction of focus and stigmation tuning from one small change. For an experienced operator, focus and stigmation tuning is a sequential decision process in which each action depends on the response to the previous one and tuning terminates on the operator's own judgement. Reinforcement learning (RL) is a natural framework for learning such sequential behaviour, because an agent can take exploratory probe steps that temporarily worsen the image to reveal the direction and magnitude of defocus and astigmatism and converge faster on the optimal state. RL has been applied to one-dimensional autofocus of optical microscopes and cameras~\citep{yu2018robotic,zhang2024drlaf,zhu2025expert} and to TEM alignment in simulation~\citep{asimov2024d12,xu2022augmented,jinschek2024}. For SEM, Jang et al.\ trained a deep reinforcement learning agent~\citep{jang2020autonomous}, and Lee et al.\ trained a convolutional neural network (CNN)~\citep{lee2021dual}, both tuning only focus. Both were trained on unreleased datasets limited to simple morphologies such as TEM grids, tin balls, and gold nanoparticles~\citep{jang2020autonomous,lee2021dual}, and neither considers stigmation. The DeepFocus dataset~\citep{schubert2023deepfocusdata}, the only publicly available SEM aberration dataset, consists of 400 micrograph pairs acquired at random aberration states on a single type of biological sample~\citep{schubert2024deepfocus}. While suitable for single-step algorithms that estimate aberrations from an image pair, this dataset cannot be used to train or benchmark algorithms or closed-loop controllers that perform multi-step tuning from a random state to the optimal imaging condition.

This work introduces \name{}, a dataset and RL environment that captures the response of a physical SEM across diverse real specimens. An automated script images many combinations of focus, stigmator-X, and stigmator-Y settings centred on an expert-tuned optimal value to produce a focus--stigmation volume dataset. Covering 40 volumes and a total of \num{25346} micrographs across diverse morphologies and magnifications, the dataset provides a reusable environment and standardized benchmark in which any autofocus and autostig algorithm can be validated. Using this environment, a lightweight proximal policy optimization (PPO)~\citep{schulman2017ppo} RL agent is trained to tune focus and stigmation with an automatic stop condition, achieving better performance than all other benchmarked methods when both success rate and speed are considered.

\section{The \name{} dataset}
\label{sec:dataset}

\begin{figure}[t]
\centering
\includegraphics[width=\linewidth]{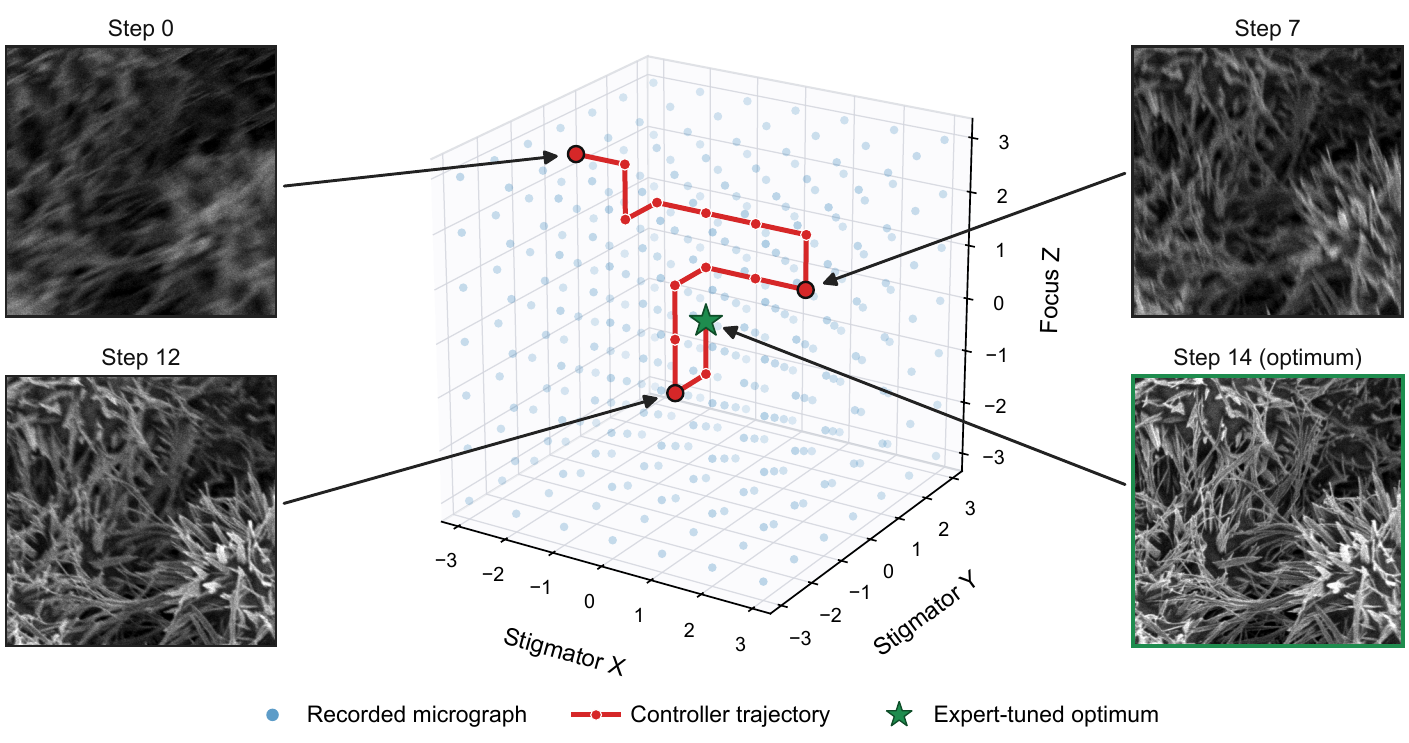}
\caption{\textbf{Example tuning trajectory in an exhaustively sampled grid volume dataset.} The three-dimensional lattice spans the control space of focus ($z$), stigmator X ($x$), and stigmator Y ($y$) with the expert-tuned optimum at its centre. An example 14-step tuning trajectory traverses this $7\times7\times7$ \name{} focus--stigmation volume one grid step at a time, and the four micrographs show progressive improvement from step 0 to step 14 along the trajectory. Any multi-step trajectory of control adjustments can be executed and evaluated offline.}
\label{fig:concept}
\end{figure}

All micrographs were acquired on a Hitachi SU7000 FE-SEM at the Open Centre for the Characterization of Advanced Materials (OCCAM) using the upper detector (UD) at a fast scan speed, with accelerating voltage and beam parameters varied across specimens and sessions. At each site, an experienced SEM operator selects a region and manually tunes focus and both stigmators to obtain the sharpest achievable image. This setting defines the optimum and the centre of the collected parameter volume dataset. The stage position is then fixed, and a Python script changes the focus and two stigmator values automatically with Hitachi's \texttt{hihi} package and visits every combination of
\begin{equation}
(z, x, y) \in \{-h,\dots,h\}^3, \qquad h \in \{3, 4, 5\},
\end{equation}
where $z$ is the focus offset and $x$ and $y$ are the stigmator-X and stigmator-Y offsets from the optimum, with each step changing focus, stigmator X, or stigmator Y by a fixed increment, and one live-view micrograph is captured at each state. This parameter-space grid volume sampling yields $7^3=343$, $9^3=729$, or $11^3=\num{1331}$ images per volume. Step sizes for $z$, $x$, and $y$ were chosen so that each step produces a visually noticeable change in image quality. As lower magnifications are less visually sensitive to small parameter changes, step sizes vary across magnifications from 8 to 80 digital-to-analogue converter (DAC) units for focus and from 8 to 180 DAC units for the stigmators. Since a $7^3$ volume required approximately 6 minutes and a $9^3$ volume required approximately 17 minutes of beam exposure, the size of each grid volume was adjusted based on the beam sensitivity of that region on the specimen to avoid excessive hydrocarbon contamination, which darkens micrographs captured later. Every image is recorded with its lattice index in the grid volume, which gives the number of steps along $z$, $x$, and $y$ away from the optimum. \cref{fig:concept} shows an example $7\times7\times7$ grid volume and a tuning path to the optimum one step at a time from a random starting point. The volume allows any multi-step trajectory of control adjustments within the step limit of the dataset. As the focus--stigmation volumes are also independent of one another, new volumes can be added to the dataset at any time, with \name{} v1.0 currently released.

\begin{figure}[t]
\centering
\includegraphics[width=\linewidth]{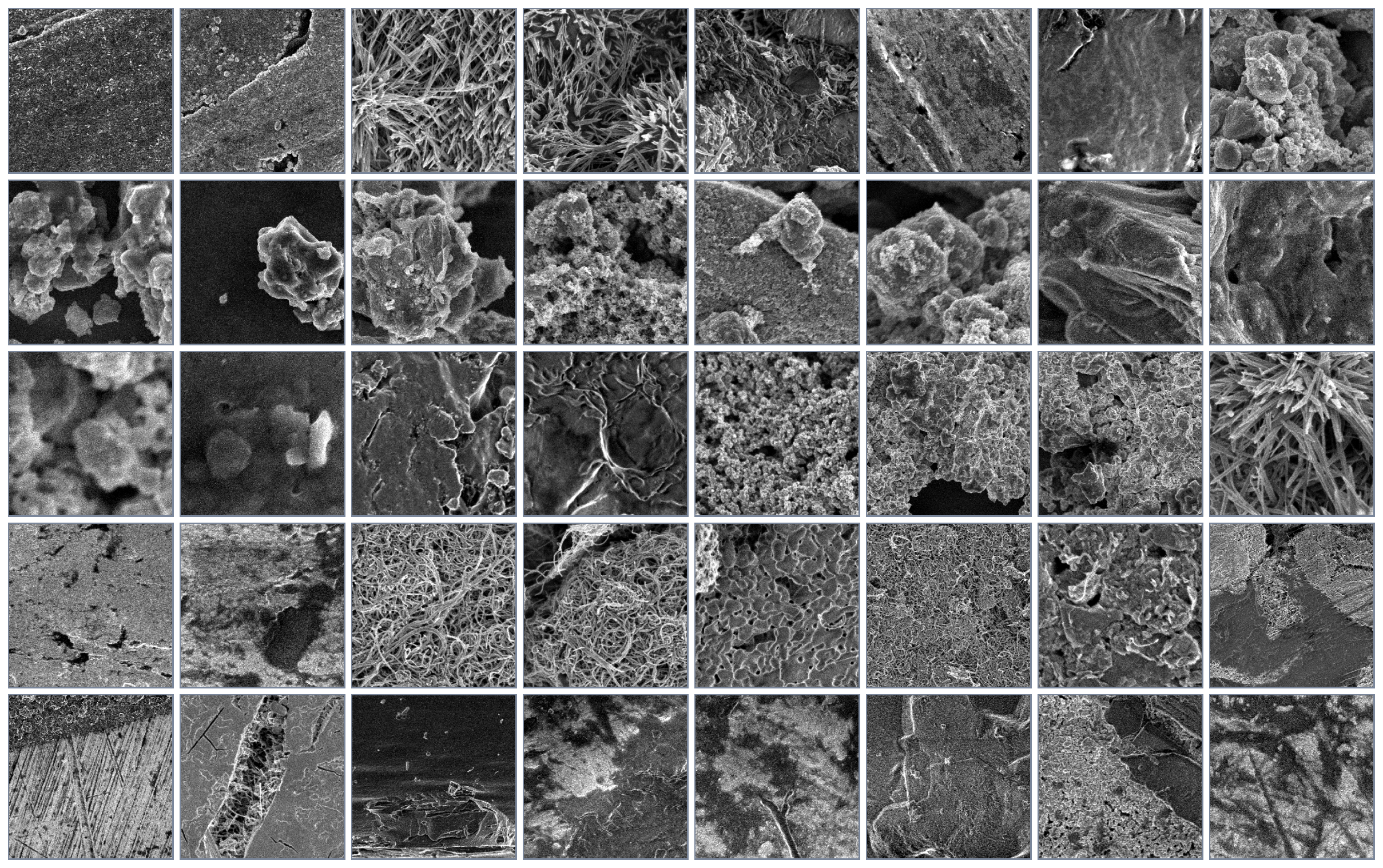}
\caption{\textbf{All regions in \name{} demonstrating specimen diversity across the 40 benchmark volumes.} Micrographs at the expert-tuned optimum $(0,0,0)$ of every volume in \name{}, spanning magnifications from 3,500$\times$ to 40,000$\times$ across synthesized catalysts, carbon specimens, and metallic surfaces.}
\label{fig:gallery}
\end{figure}

\begin{figure}[t]
\centering
\includegraphics[width=0.6\linewidth]{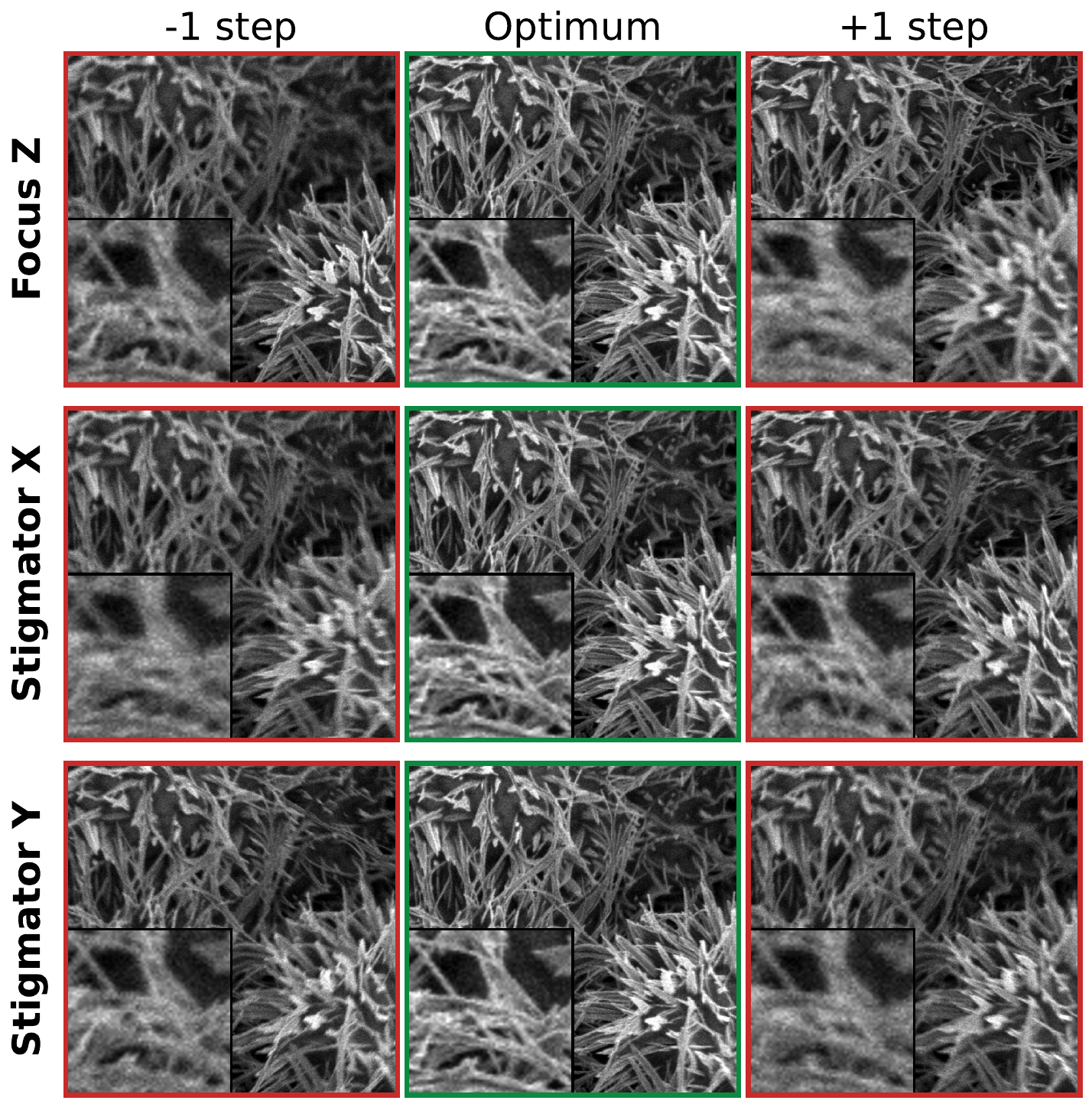}
\caption{\textbf{Micrographs at the optimum and one step away along the $z$, $x$, and $y$ axes.} Each row displaces one control (focus, stigmator X, or stigmator Y) by one lattice step on either side of the optimum, shown in the centre column. A focus offset blurs the features evenly, whereas a stigmator offset often stretches them along one direction and blurs them slightly.}
\label{fig:cross}
\end{figure}

\name{} v1.0 consists of 40 volumes totalling \num{25346} micrographs, which are made up of 13 volumes of $7^3$, 25 of $9^3$, and 2 of $11^3$. The 10 specimens include synthesized catalysts such as Ru-doped manganese oxide on titanium grids and various transition-metal-doped cobalt oxides on fluorine-doped tin oxide (FTO) glass, carbon nanotube and fibrous carbon straw specimens, silver surfaces, and uncorroded and corroded copper coin surfaces. Captured regions were selected to cover diverse visual morphologies as shown in \cref{fig:gallery}. \cref{fig:cross} shows the micrographs at the optimum and one lattice step away from the optimum along each axis, demonstrating the two kinds of degradation that defocus and astigmatism induce. Over- or under-focus blurs the micrograph evenly in every direction, whereas astigmatism stretches features along one direction and blurs them slightly.

\section{Methods}
\label{sec:method}

\subsection{Environment and evaluation protocol}
\label{sec:env}\label{sec:mdp}\label{sec:splits}\label{sec:metrics}\label{sec:variance}

An RL environment is built to train the RL autofocus and autostig agent, where tuning is formulated as an episodic, partially observable Markov decision process~\citep{kaelbling1998pomdp} on a focus--stigmation volume. The state of the microscope at step $t$ is its lattice coordinate $p_t = (z_t, x_t, y_t)$, with the agent only seeing the micrograph $I_t = I(p_t)$ recorded at that coordinate. At each step the agent chooses one of 13 discrete actions, which are a fine ($\pm1$ step) or coarse ($\pm2$ steps) adjustment of focus, stigmator X, or stigmator Y, and a \STOP{} action that ends tuning. Rather than clamping moves at the edge of the recorded volume, which would provide an artificial wall that does not exist on a real microscope, each volume is surrounded by an open two-step margin synthesized by fitting a Gaussian modulation transfer function (MTF) beam model~\citep{binding2013mapfost} to the recorded micrographs and blurring the nearest boundary micrograph by the additional beam spread. Any action that moves more than two steps outside the recorded lattice terminates the episode immediately as an out-of-bounds failure. An episode otherwise ends when the agent selects \STOP{} or when the step budget runs out, and it counts as a success only if the agent stops at the expert-tuned optimum $p^\star = (0,0,0)$ on its own. Each tuning action that returns a micrograph counts as one step, including a request for a setting already imaged earlier in the same episode.

All methods are evaluated with five-fold cross-validation over the 40 benchmark volumes, dividing the dataset into five folds of eight volumes each. To measure sensitivity to random initialization during training, the RL agent is trained with three random seeds on every fold, giving 15 runs in total. Each held-out volume is evaluated exhaustively by starting one episode from every lattice coordinate, including the optimum itself, which gives \num{25346} episodes across the five folds. Performance is also reported on the subset of starting coordinates with strong initial stigmation, where at least one stigmator starts three or more lattice steps away from the optimum ($\max(|x_0|, |y_0|) \ge 3$). The success rate, the state when the agent stops or reaches the step budget, the number of steps used, and the distance from the optimum at which failed episodes end are reported.

\subsection{Reinforcement learning agent}
\label{sec:obs}\label{sec:reward}\label{sec:aug}

\paragraph{Sharpness features and action--state history.} Each micrograph $I_t$ is represented by two sharpness features. The first feature $l_t$ is the weakest-direction gradient energy, defined as the smaller eigenvalue of the $2\times2$ gradient structure tensor computed from $3\times3$ Sobel derivatives after Gaussian smoothing ($\sigma = 2$\,pixels),
\begin{equation}
l_t = \lambda_{\min}\!\left(\begin{bmatrix} \langle g_x^2 \rangle & \langle g_x g_y \rangle \\ \langle g_x g_y \rangle & \langle g_y^2 \rangle \end{bmatrix}\right),
\label{eq:lmin}
\end{equation}
which equals the minimum mean squared directional derivative over all orientations and is large only when edges are sharp in every direction. The second feature $s_t$ is computed after smoothing $I_t$ with a $7\times7$ median filter to suppress detector shot noise and multiplying by a two-dimensional Hann window $w$ to remove edge artifacts, and is the total Fourier magnitude within a mid-frequency band,
\begin{equation}
s_t = \sum_{k:\; r_{\min} \le \lVert k \rVert \le r_{\max}} \bigl|\mathcal{F}\{w \cdot \operatorname{med}_7(I_t)\}(k)\bigr|, \qquad r_{\min}=6,\; r_{\max}=63,
\label{eq:scalar}
\end{equation}
where $k$ indexes the spatial frequencies of the $388\times388$ image, so the band keeps spatial periods between about 6 and 65 pixels. This removes the lowest frequencies, which are dominated by image brightness and global structure, and the highest frequencies, which are dominated by detector noise. Defocus removes mid-frequency content and directional gradients in every direction, and astigmatism removes them along the direction of beam elongation, so both $l_t$ and $s_t$ fall away from the optimum along all three control axes~\citep{ong1997robust,harada2017}.

Intuitively, $l_t$ represents the weakest edge sharpness energy along any direction in the image, and $s_t$ represents the total mid-frequency sharpness energy in Fourier space. Together, they provide insight into the focus sharpness and astigmatism of the micrograph. Both features are log-transformed and standardized using the mean and standard deviation of each training fold. At each step, the agent receives a 47-feature observation vector consisting of the current standardized log features, their log change from the first micrograph of the episode, the log differences to any already-visited immediate neighbours one step away along $\pm z$, $\pm x$, and $\pm y$, and the last five steps of the episode with their log feature differences and integer step offsets $(\Delta z, \Delta x, \Delta y)$ from the current setting (\cref{si_tab_hyper}).

\paragraph{Feed-forward policy and reward.} Because the observation records the visited neighbours and the last five steps directly, the agent does not need a recurrent memory layer. A lightweight three-layer feed-forward multilayer perceptron (MLP) with hidden-layer widths of 64, 64, and 32 and $\tanh$ activations is used as the policy network, and the network is trained with PPO~\citep{schulman2017ppo,raffin2021sb3} using the hyperparameters in \cref{si_tab_hyper}. Ablation experiments across observation components, network architecture, and training regime are reported in \cref{si_ablation} (\cref{si_tab_ablation}). Each training episode starts at a random coordinate of a randomly chosen training volume. The position of the optimum is known and is used to compute the reward, but it is never given to the agent as an observation. The reward at each step is the reduction in Manhattan distance $d_t = \lVert p_t - p^\star \rVert_1$ to the optimum minus a step cost and plus a one-time bonus for reaching the optimum,
\begin{equation}
r_t = \kappa\,(d_{t-1} - d_t) \;-\; c_{\text{step}} \;+\; b\,\mathbf{1}[\text{first arrival at } p^\star],
\label{eq:reward}
\end{equation}
where $c_{\text{step}}=0.05$ is a small cost per move and $b=2$ is paid once when the agent first reaches $p^\star$. The distance term is a potential-based shaping reward~\citep{ng1999shaping}, which guides the agent toward the optimum. The scale $\kappa$ is set for each volume so that moving from a corner of the lattice to its centre returns 15, whatever the lattice size. Stopping at the optimum earns $+10$, stopping elsewhere costs $8 + 0.5\,d_t$, and running out of steps or stepping more than two steps outside the recorded lattice costs 8.

\paragraph{Training augmentation.} Since each training fold holds only 32 volumes, an agent trained on the raw volumes alone could have trouble generalizing to other morphologies. To augment the real focus--stigmation volumes, \num{2480} synthetic volumes per fold are generated by interpolating the log sharpness features of every compatible volume pair. The log sharpness features at each point in a synthetic volume are the coordinate-wise linear combination of those of the two volumes, $\log f_{\text{synthetic}}(p) = (1-w)\,\log f_A(p) + w\,\log f_B(p)$, for $w = 1/6, 2/6, 3/6, 4/6, 5/6$. Half of the training is performed on synthetic blended volumes.

Further augmentation is done on both blended and original volumes to simulate brightness change and noise. During training, each log feature is shifted by a random per-episode contrast offset, and a small Gaussian jitter calibrated to the empirical variance across the training set is added every time a point is queried (\cref{si_tab_hyper}). Both 50\% synthetic volume blending and stochastic contrast and jitter augmentation are active from the start across all $3.5\times10^6$ training steps, without a curriculum warmup (\cref{si_tab_hyper}). All augmentations are applied to the training folds only, and all held-out evaluation uses the real, unperturbed micrographs.

\subsection{Benchmark baselines}
\label{sec:baselines}

The RL agent is compared with 13 baselines, which are stop at start, random sampling, four classical searches, a spectral rule, a model-based estimator, two Gaussian process methods, a focus-pair convolutional network, and two imitation-learning policies. All methods run in the same environment as the RL agent and have the same rules for charging step costs.
Published baselines optimize the sharpness measures prescribed in their respective papers: $3\times3$ median-filtered image variance for fixed-step coordinate sweep, and normalized image variance for Nelder--Mead, BEACON, and exploitation-only Gaussian process regression. For generic search baselines without a prescribed metric (random sampling, greedy hill climbing, and quadratic line search), a candidate pool of six scalar sharpness features (image variance, normalized image variance, Tenengrad, Laplacian variance, Brenner gradient, and the band-pass-filtered Fourier energy $s_t$ of \cref{eq:scalar}) is evaluated on the training volumes of each fold, and the feature achieving the highest training success rate is selected before held-out evaluation. At the 50-step budget, this procedure selects $s_t$ across all five folds for all three methods, therefore it is used as the sharpness feature for these three baselines.
The supervised baselines are trained from scratch following the practice and hyperparameters in their respective papers and published codebases. For benchmarked methods that require fitted parameters, such as feature standardization and beam models, all fitting is performed on the training folds only to prevent data leakage.

\paragraph{Reference floors and classical searches.} The two floors are \emph{stop at start}, which stops immediately, and \emph{random sampling}, which images random settings and tunes the microscope to the sharpest one. \emph{Fixed-step coordinate sweep}~\citep{batten2000} scans focus, stigmator X, and stigmator Y one after another at a fixed step size ($\pm2$) after $3\times3$ median filtering and moves to the setting of highest image variance on each axis. \emph{Greedy hill climbing} checks all neighbours along each axis ($\pm1$ along focus, stigmator X, and stigmator Y, 6 steps in total) and stops when no neighbour is sharper. \emph{Quadratic line search}, similar to the tuning algorithm in AutoRASOR~\citep{zhang2026autorasor}, cycles through the three axes, fits a parabola to three sharpness measurements at offsets of $-2$, $0$, and $+2$ steps along the active axis, jumps to the setting of maximum predicted sharpness, and stops when a full cycle does not shift position. \emph{Nelder--Mead}~\citep{nelder1965simplex,rudnaya2011autofocus} runs a simplex search on normalized image variance over all three axes at once.

\paragraph{Spectral, model-based, Bayesian, and supervised methods.} The \emph{fast Fourier transform (FFT) sector rule}~\citep{ong1997robust,holburn2023} decides which way to step focus by comparing the spectra of an over- and an under-focused image, and compares four directional sectors of the spectrum against hand-tuned thresholds to decide which stigmator to adjust. \emph{MAPFoSt}~\citep{binding2013mapfost} estimates defocus and astigmatism from pairs of images taken at a known focus offset, using optical and stigmator calibration matrices fitted by least squares on each fold's training volumes. \emph{BEACON}~\citep{pattison2025beacon} runs Gaussian process Bayesian optimization (GP-BO) with an anisotropic Mat\'ern $3/2$ kernel and upper-confidence-bound acquisition following the authors' implementation, and stops at the maximum of the posterior mean after a fixed iteration budget. A simpler \emph{exploitation-only GP regression} baseline fits a radial-basis-function Gaussian process regressor to five initial samples (matching BEACON's initialization) and iteratively moves to the predicted maximum within a $\pm2$-step window re-centred on the sharpest setting seen so far. The \emph{focus-pair CNN} follows DeepFocus~\citep{schubert2024deepfocus} and trains the stacked two-dimensional convolutional network from the authors' released training script to convergence at $10^6$ iterations per fold to predict the three-dimensional aberration offset from two micrographs taken one focus step above and below the current setting, applied over three closed-loop correction steps. The model is not fine-tuned on held-out volumes to remain fair to the other methods benchmarked here, whereas the DeepFocus paper demonstrated generalization to an unseen sample on the same microscope and settings, and relied on fine-tuning when transferring to a different microscope with different settings. Finally, \emph{imitation learning} trains a policy with the same observation as the RL agent to copy an oracle that always takes the shortest path to the optimum using DAgger~\citep{ross2011dagger}, and two variants, with and without the RL training augmentations, are reported.

\FloatBarrier
\section{Results}
\label{sec:results}\label{sec:benchmark}\label{sec:failures}

\begin{table}[!htbp]
\centering
\small
\caption{\textbf{Benchmark on held-out volumes.} Macro exact-optimum success rate (stopping at $(0,0,0)$) at step budgets of 50 and 25, mean number of steps used at the 50-step budget, and mean Manhattan distance from the optimum (in lattice steps) at which failed episodes end. All values are macro-averaged across the 40 held-out volumes over five-fold cross-validation (\num{25346} starting coordinates). The RL agent row reports the mean $\pm$ standard deviation across 3 training seeds per fold (15 trained models). Full cap-50 failure-mode and terminal-position breakdowns, including out-of-bounds episodes, are reported in \cref{si_tab_outcomes,si_tab_positions}.}
\label{tab:benchmark}
\setlength{\tabcolsep}{6.0pt}
\begin{tabular}{@{}l c c c c@{}}
\toprule
 & \multicolumn{2}{c}{Success} & & Distance \\
\cmidrule(lr){2-3}
Method & cap 50 & cap 25 & Steps & at failure \\
\midrule
Stop at start & 0.002 & 0.002 & 1.0 & 6.26 \\
Random sampling & 0.087 & 0.018 & 50.0 & 3.07 \\
\midrule
Fixed-step sweep~\citep{batten2000} & 0.374 & 0.144 & 30.0 & 4.36 \\
Greedy hill climbing & 0.708 & 0.096 & 37.6 & 2.36 \\
Quadratic line search & 0.788 & 0.128 & 28.0 & 5.52 \\
Nelder--Mead~\citep{rudnaya2011autofocus} & 0.372 & 0.083 & 28.6 & 5.17 \\
FFT-sector rule~\citep{ong1997robust} & 0.201 & 0.195 & 37.8 & 3.54 \\
MAPFoSt~\citep{binding2013mapfost} & 0.074 & 0.074 & 9.3 & 3.20 \\
BEACON (GP-BO)~\citep{pattison2025beacon} & 0.246 & 0.116 & 22.8 & 11.18 \\
GP regression (exploitation only) & 0.157 & 0.157 & 10.3 & 4.72 \\
\midrule
DeepFocus (focus-pair CNN)~\citep{schubert2024deepfocus} & 0.011 & 0.011 & 5.9 & 6.99 \\
Imitation (DAgger)~\citep{ross2011dagger} & 0.448 & 0.418 & 15.1 & 2.17 \\
Imitation (DAgger) + augmentation & 0.490 & 0.481 & 12.2 & 1.78 \\
\midrule
\textbf{RL agent (this work)} & {\boldmath$0.805 \pm 0.005$} & {\boldmath$0.661 \pm 0.006$} & 22.6 & 2.48 \\
\bottomrule
\end{tabular}

\end{table}

\begin{figure}[!htbp]
\centering
\includegraphics[width=\linewidth]{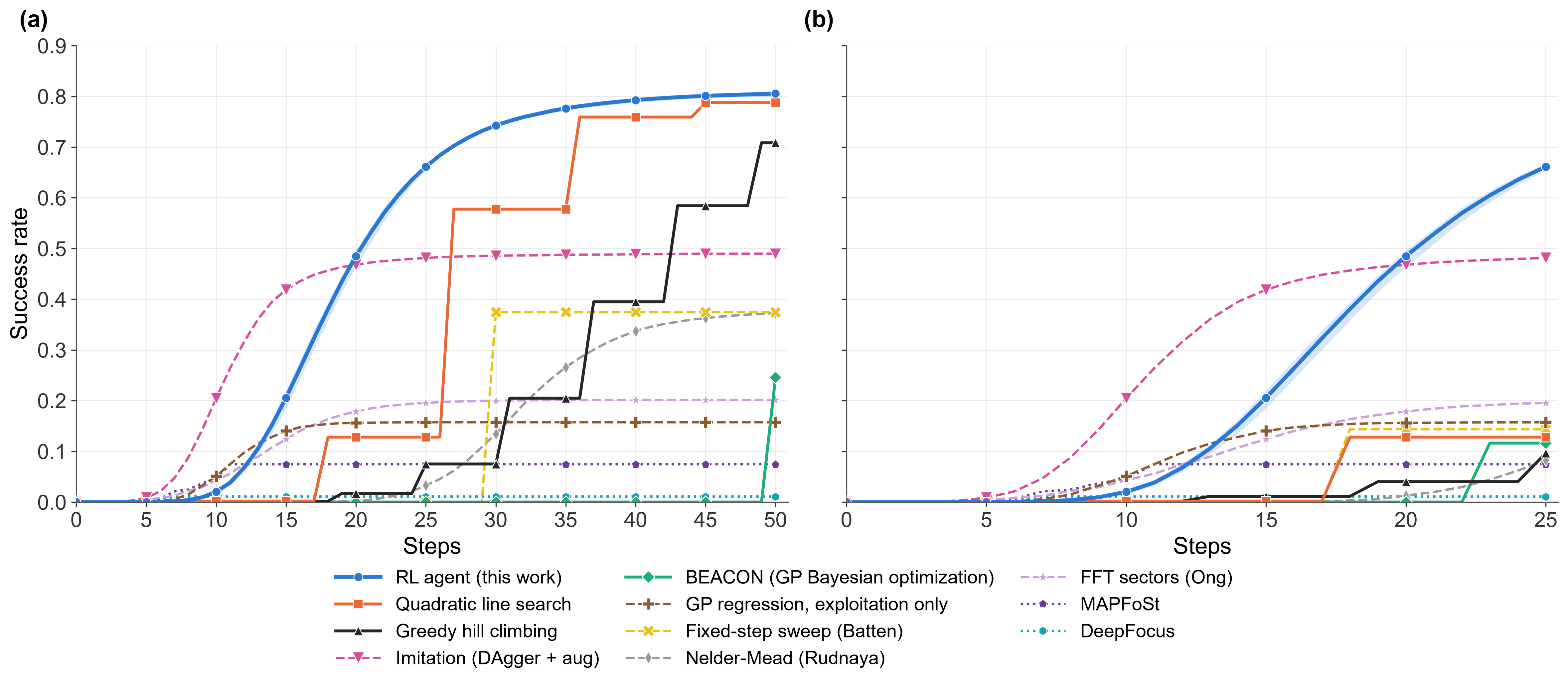}
\caption{\textbf{Cumulative success rate across tuning steps.} Macro exact-optimum success rate across the 40 held-out volumes (\num{25346} starting coordinates) as a function of steps used under \textbf{(a)} the 50-step budget and \textbf{(b)} the 25-step budget reported in \cref{tab:benchmark}. An episode counts as a success by step $t$ only if the method terminates on its own at the exact optimum $(0,0,0)$ within $t$ steps. Baseline hyperparameters are selected on each fold's training volumes for the respective 50-step or 25-step budget, whereas the same trained RL policies are evaluated in both panels without retraining. The RL agent curve shows the mean across 3 training seeds per fold (15 runs) with the shaded band spanning the minimum to maximum across seeds.}
\label{fig:step_budget}
\end{figure}

At the 50-step budget across all starting coordinates, the RL agent achieves the highest macro exact-optimum success rate of $0.805 \pm 0.005$ while using an average of 22.6 steps (\cref{tab:benchmark}, \cref{fig:step_budget}a). Quadratic line search reaches a comparable 50-step success rate of $0.788$ but requires 28.0 steps on average. The RL agent outperforms greedy hill climbing ($0.708$ in 37.6 steps), imitation learning with augmentation ($0.490$ in 12.2 steps), fixed-step coordinate sweep ($0.374$), Nelder--Mead simplex search ($0.372$), BEACON Bayesian optimization ($0.246$), the FFT-sector rule ($0.201$), exploitation-only GP regression ($0.157$), MAPFoSt ($0.074$), and DeepFocus ($0.011$).

\begin{figure}[!htbp]
\centering
\includegraphics[width=\linewidth]{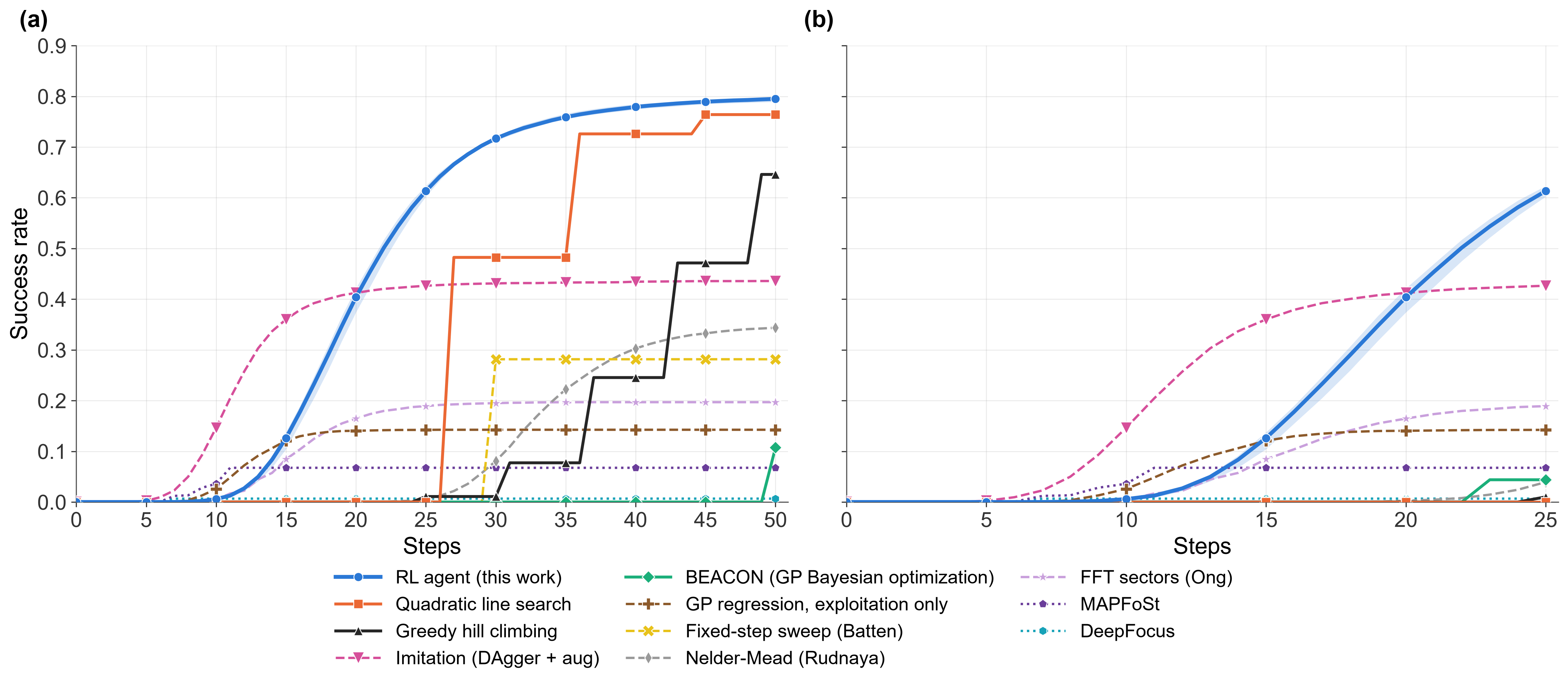}
\caption{\textbf{Cumulative success rate from starting coordinates with strong initial stigmation.} Macro exact-optimum success rate across the 40 held-out volumes evaluated on starting coordinates where at least one stigmator begins three or more lattice steps from the optimum ($\max(|x_0|, |y_0|) \ge 3$, \num{16896} starting coordinates) under \textbf{(a)} the 50-step budget and \textbf{(b)} the 25-step budget. As in \cref{fig:step_budget}, baseline hyperparameters are selected on each fold's training volumes for the respective step budget, while the same trained RL policies (3 training seeds per fold, 15 runs, shaded minimum-to-maximum band) are evaluated in both panels without retraining.}
\label{si_fig_high_stig}
\end{figure}

The advantage of the RL agent is most pronounced when the step budget is restricted or when initial astigmatism is large (\cref{fig:step_budget,si_fig_high_stig}). When the step budget is limited to 25 (\cref{fig:step_budget}b), the RL agent achieves a success rate of $0.661 \pm 0.006$, whereas quadratic line search drops to $0.128$ and greedy hill climbing drops to $0.096$ because sequential axis sweeps and local coordinate steps cannot cycle through focus and both stigmators enough times before the budget expires. Imitation learning with augmentation (DAgger + augmentation) approaches the optimum quickly at first, reaching $0.419$ by step 15 and $0.481$ by step 25, but plateaus at $0.490$ at step 50 as it cannot fine-tune to the optimum. On starting coordinates with strong initial stigmation ($\max(|x_0|, |y_0|) \ge 3$ steps, \cref{si_fig_high_stig}), the RL agent maintains a success rate of $0.795 \pm 0.005$ at 50 steps and $0.613 \pm 0.011$ at 25 steps, whereas quadratic line search cannot reach the optimum within this smaller budget ($0.000$) and requires the 50-step budget to reach $0.764$. Other methods also suffer under strong initial stigmation: the success rate of greedy hill climbing falls from $0.708$ to $0.646$ at 50 steps ($0.010$ at 25 steps), and fixed-step sweep drops from $0.374$ to $0.282$.

At the 50-step budget, the RL agent finishes at the exact optimum $(0,0,0)$ on 81.7\% of all episodes (80.5\% stopping at $(0,0,0)$ and 1.1\% remaining at $(0,0,0)$ when the budget is exhausted), 1 step away from the optimum on 9.3\%, 2 steps away on 2.6\%, 3 or more steps away on 5.9\%, and outside the two-step boundary margin on only 0.6\% (\cref{si_tab_outcomes,si_tab_positions}). When the RL agent fails to stop at the exact optimum within 50 steps, its terminal position is on average 2.48 Manhattan steps from the optimum (\cref{tab:benchmark}). By contrast, failed episodes of quadratic line search end at a mean distance of 5.52 steps from the optimum, landing five or more steps away in 51.0\% of failures compared with 18.5\% for the RL agent.

\FloatBarrier

\section{Discussion}
\label{sec:discussion}\label{sec:why_scalar}\label{sec:complementary}\label{sec:nonterm}\label{sec:limitations}

Self-driving SEM requires robust automated focus and stigmator correction that works on the diverse set of morphologies that it could encounter. Progress toward this goal has been difficult to measure, because tuning methods are usually developed on calibration standards or in simulation and evaluated on a few live runs that cannot be reused to benchmark and compare other methods~\citep{spurgeon2021,pratiush2025hackathon}. \name{} addresses this gap by recording the response of a physical microscope on a dense lattice around the expert-tuned optima across 40 volumes totalling \num{25346} micrographs of real specimens, so that any closed-loop controller can be trained or validated offline on real data. Because the micrographs are captured on real-world samples and on an actual SEM, they already contain the physics and noise of the column, detector, and specimen, whereas simulators or digital twins have to model these effects explicitly and still face the problem of sim-to-real transfer.

\name{} also enables hardware-free development of focus and stigmation tuning algorithms. Training an RL agent or other models directly on a real SEM is expensive and destructive to the sample, as a large amount of beam time is required. After roughly 10 hours spent capturing this dataset once on the Hitachi SU7000 FE-SEM, an RL agent can be trained offline for millions of steps in a fraction of the capture time and evaluated exhaustively across \num{25346} starting states, multiple random seeds, and ablation variants without further beam exposure. On a live instrument at roughly one second per micrograph, training a single fold would require more than 40 days of continuous imaging and would destroy the specimen under heavy beam exposure. Separating data collection on the microscope from algorithm design also allows researchers without access to an SEM to develop and compare closed-loop tuning methods on real data. The same acquisition workflow can be applied to other adjustments of an autonomous microscope, such as aperture alignment, and the acquisition script is released with the benchmark for this purpose.

Through ablation testing, it was found that two scalar sharpness features are sufficient for the RL agent. A short sequence of moves across focus and both stigmators can reveal the sign and size of each aberration, from which the RL agent infers the direction and magnitude to move. Directional Fourier channels or machine-learned embeddings on raw micrographs could in principle infer the direction of astigmatism from a single frame or focus pair, but on real specimens astigmatism can be hard to separate from the microstructure of the specimen itself, such as aligned nanowires, fibrous carbon, fracture cracks, or oriented grains. With limited real training volumes and the wide morphological diversity encountered in SEM, models trained on directional or raw-image features could overfit to specimen textures instead of isolating the optical response of the beam, as seen with the FFT-sector rule and DeepFocus in the benchmark. Model-based estimators such as MAPFoSt similarly struggle when optical and stigmator sensitivity constants vary by more than an order of magnitude across specimens and magnifications. When given the ground-truth direct path to the optimum, supervised imitation (DAgger) does not outperform the RL agent and frequently stops one step away (\cref{si_tab_outcomes}). As each single step reveals only a partial view of the local sharpness landscape, imitating a straight path to the optimum does not teach the policy how to explore and interpret the beam response, whereas the RL agent benefits from freely exploring the exhaustively sampled volume during training.

As magnification and other beam parameters change the image response produced by focus and stigmation adjustments, a general autofocus and autostig algorithm should remain invariant to magnification, absolute control values, and instrument-specific stigmator orientations. \name{} spans more than an order of magnitude in magnification from 3,500$\times$ to 40,000$\times$ with various step sizes, and the RL agent operates purely on relative, orientation-invariant sharpness changes rather than absolute focus and stigmator values. This formulation avoids locking the controller to a single magnification or to one microscope's stigmator convention. For example, stigmator X and Y map to vertical/horizontal and diagonal stretch on the Hitachi SU7000, whereas other SEMs could differ. Trained across multiple magnifications on these relative responses, a single lightweight policy can adapt across magnifications once paired with magnification-appropriate step sizes. On a live instrument, every capture adds electron dose and hydrocarbon contamination, making the step budget critical for beam-sensitive specimens. The RL agent achieves both fast convergence and a high exact-optimum success rate, maintaining strong performance even when the step budget is tightly limited (\cref{fig:step_budget}).

The RL agent proposed in this work was also tested live on a Hitachi SU7000 FE-SEM alongside three other high-performing methods from the benchmark (imitation learning with DAgger and augmentation, quadratic line search, and greedy hill climbing) on unseen electrodeposited Ni--Mo hydrogen evolution reaction (HER) catalysts on Ni foil substrates. Each autofocus and autostig method was tested 10 times on each of three HER specimens, with full methods and results provided in \cref{si_live_eval}. Under the moderate defocus and astigmatism typical of routine operation, the RL agent performs comparably to greedy hill climbing in visual quality while tuning substantially faster, and outperforms both quadratic line search and DAgger on human and vision-language model (VLM) ratings while achieving comparable Fourier ring correlation improvement. Under extreme defocus, greedy hill climbing recovers a clear image more reliably. While this live trial demonstrates practical real-world transfer, evaluating different methods on small sets of distinct random spots yields less reliable comparisons than \name{}, which enables controlled, reproducible offline benchmarking of every method across identical regions, starting states, step budgets, and cross-validation folds. The live test also highlights a limitation of the RL agent. The agent's performance on unseen specimens depends on both the morphological diversity and the aberration range covered in \name{}, and is limited by and biased toward the training set. This finding aligns with the leave-one-session-out cross-validation in \cref{si_loso} (\cref{si_tab_loso}), where splitting folds by acquisition session date separates material classes and reduces the RL agent's 50-step success rate by 7.5 percentage points relative to random five-fold cross-validation.

Another limitation of \name{} is the discrete step size of the dataset. Because a recorded volume divides the parameter space into regular lattice steps, the amount of adjustment per step is fixed once the dataset is captured, which constrains algorithms that tune with a continuous step size. The resolution of the grid volume can be increased by sampling at a finer step size, but this increases the number of captures cubically and thus the acquisition time, increasing sample drift and degradation as beam exposure increases. A further limitation is that only one micrograph is captured at each lattice point, so each state only captures one instance of the effects that change during live imaging, such as charging, stage drift, or hydrocarbon contamination. As the script is designed to capture states sequentially starting near the optimum, the micrographs with larger focus and stigmator offsets tend to exhibit greater drift and contamination, shifting their morphology and brightness. The contrast shift and jitter augmentations (\cref{sec:aug}) are implemented to keep the agent from memorizing the fixed noise of each frame and to mitigate shifting contrast and brightness. Finally, all 40 volumes were acquired on one microscope, with optima tuned by one expert operator, making the dataset instrument-specific and subject to human judgement of how a tuned image should look. The acquisition script and benchmark are released openly so that volumes from other instruments, operators, and materials can be added.

\section*{Data and code availability}
The \name{} v1.0 dataset (40 benchmark focus--stigmation volumes comprising \num{25346} PNG micrographs) is available on Zenodo at \url{https://doi.org/10.5281/zenodo.25042491} under a CC-BY 4.0 license. The code is available at \url{https://github.com/zzy-kevin/SEM-FASTGym}.

\section*{Author contributions}
K.Z. conceptualized this project and collected all data. K.Z., M.M., and L.M. designed the RL agent. K.Z. and M.M. trained the agent and analyzed the results. Y.L., Y.Z., M.S., Z.Y.W., D.Y., J.Z., and Y.B. synthesized and provided SEM specimens. K.Z. wrote the manuscript. K.Z., M.M., L.M., and J.H.S. edited the manuscript. J.H. and J.H.S. supervised, acquired funding, and provided resources for the study. All authors reviewed the manuscript.

\section*{Acknowledgements}
We thank the funding from NSERC Discovery Grants and Acceleration Consortium Moonshot Grant for supporting this work. This research was undertaken thanks in part to funding provided to the University of Toronto's Acceleration Consortium from the Canada First Research Excellence Fund (grant number CFREF-2022-00042). We acknowledge the support of the Natural Sciences and Engineering Research Council of Canada (NSERC) Discovery Grant, [funding reference number RGPIN-2025-06490, RGPIN-2023-04843].

The authors gratefully acknowledge support from the NSERC CREATE for Accelerated Discovery (AccelD) training program hosted by the Acceleration Consortium (Grant \#596133-2025).

\bibliographystyle{unsrtnat}
\bibliography{refs}

\beginsupplement
\begin{center}
{\LARGE\bfseries Supplementary Information}\\[12pt]
\end{center}

\section{Training hyperparameters}
\label{si_hyper}

\begin{table}[!htbp]
\centering
\small
\caption{\textbf{Hyperparameters of the RL agent.}}
\label{si_tab_hyper}
\begin{tabularx}{\linewidth}{@{}>{\raggedright\arraybackslash}p{0.36\linewidth} X@{}}
\toprule
Parameter & Value \\
\midrule
Algorithm & Proximal policy optimization (Stable-Baselines3) \\
Actor and critic networks & Separate 3-layer feed-forward MLPs, $64\times64\times32$, $\tanh$ activations (\num{19086} total parameters) \\
Learning rate & $3\times10^{-4}$ \\
Discount $\gamma$, generalized advantage estimation (GAE) $\lambda$ & 0.99, 0.95 \\
Rollout length, minibatch size, epochs & \num{1024}, 256, 10 \\
Clip range, value coefficient, entropy coefficient & 0.2, 0.5, 0.01 \\
Maximum gradient norm & 0.5 \\
Sharpness features & Weakest-direction gradient energy $l_t$ (\cref{eq:lmin}) and mid-frequency Fourier energy $s_t$ (\cref{eq:scalar}) \\
Observation (47 features) & Standardized $\log l_t$ and $\log s_t$ of current micrograph (2), log change $\log(f_t/f_0)$ from initial micrograph (2), 6 immediate lattice neighbours $\times$ (visited flag $+$ 2 log differences $\log f_{\text{nb}} - \log f_t$) (18), last 5 steps $\times$ (2 log differences $\log f_{\text{past}} - \log f_t$ $+$ 3 integer offsets $\Delta z, \Delta x, \Delta y$) (25) \\
Episode horizon and boundary & 50 steps maximum, 2-step open-world Gaussian MTF beam-model margin (episode ends as an out-of-bounds failure if $>2$ steps outside the lattice) \\
Training start distribution & Uniform across all lattice coordinates of the sampled training volume \\
Synthetic volume interpolation & 5 linear blends ($w = 1/6,\dots,5/6$) per compatible training volume pair (\num{2480} blended volumes per fold), sampled with probability 0.5 throughout training \\
Training schedule & $3.5\times 10^6$ steps with 50\% synthetic blended volumes, per-episode log-contrast scaling ($\sigma \approx (0.31, 0.30)$), and per-step Gaussian jitter ($\sigma \approx (0.031, 0.028)$) active from step 0 (\cref{sec:aug}) \\
Reward function & \cref{eq:reward} with step cost $c_{\text{step}}=0.05$, first-entry bonus $b=2$, corner-to-centre shaping return normalized to 15, correct stop $+10$, wrong stop $-(8 + 0.5\,d_t)$, and truncation or out-of-bounds penalty $-8$ \\
\bottomrule
\end{tabularx}
\end{table}

\clearpage
\section{Ablation analysis of agent components}
\label{si_ablation}

To evaluate the contribution of each observation component, network architecture, and training regime choice, one element of the RL agent is removed or replaced at a time relative to a three-stage curriculum baseline ($1.0\times10^6$ steps on clean real volumes, $0.5\times10^6$ steps adding 50\% synthetic blended volumes, and $2.0\times10^6$ steps adding contrast scaling and Gaussian jitter, achieving $0.798 \pm 0.025$), while keeping the reward function, $3.5\times10^6$-step training budget, and five-fold, three-seed evaluation protocol fixed (\cref{si_tab_ablation}). Increasing the policy and value networks from three hidden layers ($64\times64\times32$, \num{19086} parameters) to two wider layers ($256\times256$, \num{159758} parameters) gives a similar success rate of $0.804 \pm 0.019$, while a narrower three-layer network ($64\times32\times32$, \num{12878} parameters) and a deeper four-layer network ($64\times64\times32\times32$, \num{21198} parameters) reach $0.786$ and $0.784$, respectively. Because all four feed-forward sizes perform within $0.02$ of one another, the $64\times64\times32$ network is used as the default model, as it matches the $256\times256$ network with fewer than one-eighth as many parameters and faster training and inference.

Among the observation components, the five-step trajectory history and the six immediate neighbours contribute the most to performance. Removing the five-step history causes the largest drop in success ($0.707$, $-0.091$) and nearly triples the fraction of episodes that fail to stop from 6.5\% to 19.1\%. Shortening the history from five steps to two steps still lowers success by $0.059$ ($0.739$), as two steps are insufficient to track recent moves across focus and both stigmators. Removing the six immediate neighbours reduces success by $0.081$ ($0.717$) and increases the mean episode length from 21.9 to 29.0 steps, because the agent must revisit adjacent coordinates to confirm that it has reached a peak. Using only the mid-frequency Fourier energy $s_t$ ($0.709$, $-0.089$) or only the weakest-direction gradient energy $l_t$ ($0.735$, $-0.063$) also lowers held-out success, indicating that spatial-domain directional derivatives and frequency-domain band energy provide complementary information across specimen morphologies. By contrast, removing the log change from the first micrograph of the episode produces only a small drop ($0.768$, $-0.030$), and removing the standardized log features of the current micrograph leaves performance essentially unchanged ($0.800$, $+0.002$), showing that relative log differences across visited neighbours and recent steps are sufficient for closed-loop tuning.

Replacing the first layer with a parameter-matched recurrent network (shared 32-unit long short-term memory, LSTM, followed by $64\times32$ actor and critic MLPs) tests whether a learned recurrent state can substitute for or improve upon the explicit five-step trajectory history. When the five-step history is removed from the observation, the recurrent policy reaches $0.780 \pm 0.007$ (\num{16014} parameters), recovering $+0.073$ over the feed-forward MLP without history ($0.707 \pm 0.011$, \num{15886} parameters) and reducing non-termination from 19.1\% to 5.9\% as the LSTM learns to integrate recent moves in its hidden state. Giving the full 47-feature observation, including the five-step history, to the recurrent policy (\num{19214} parameters) yields $0.772 \pm 0.014$, indicating that the recurrent state is redundant once recent steps are provided directly. The feed-forward MLP with the five-step history ($0.798 \pm 0.025$) slightly outperforms both recurrent variants and converges faster during the first million training steps, because expressing past steps as exact log feature differences and integer coordinate offsets relative to the current setting gives the policy a direct local finite-difference stencil without requiring backpropagation through time. For the training regime, removing the three-stage curriculum and applying both 50\% synthetic volume blending and stochastic contrast and jitter augmentation from step 0 for all $3.5\times10^6$ steps yields $0.805 \pm 0.005$ ($+0.007$), showing that the clean-volume warmup is not required for convergence and that training on the full augmented distribution from the start reduces seed-to-seed standard deviation fivefold. This single-stage schedule is therefore adopted for the headline RL agent in \cref{sec:method,sec:results}. Conversely, removing synthetic interpolated volumes lowers held-out success by $0.016$ ($0.782 \pm 0.019$), removing contrast scaling and per-step Gaussian jitter lowers success by $0.020$ ($0.778 \pm 0.008$), and training on unaugmented real volumes alone lowers success by $0.027$ ($0.771 \pm 0.020$), primarily by increasing the fraction of episodes that stop one lattice step short of the exact optimum from 8.2\% to 10.5\%.

\begin{table}[!htbp]
\centering
\footnotesize
\caption{\textbf{Ablation of observation components, network architecture, and training regime.} Component ablations modify one element at a time relative to the three-stage curriculum baseline (47 observation features, \num{19086} parameters, $3.5\times10^6$ steps, $0.798 \pm 0.025$) and report macro-averaged exact-optimum success at the 50-step budget across all 40 held-out volumes (mean $\pm$ standard deviation over 3 training seeds $\times$ 5 folds, 15 runs per row) alongside the difference relative to this baseline. Removing the curriculum yields the highest success and lowest seed variance ($0.805 \pm 0.005$, $+0.007$), and this single-stage model is adopted as the headline RL agent shown in the top row and reported in the main text.}
\label{si_tab_ablation}
\setlength{\tabcolsep}{3.0pt}
\begin{tabular}{@{}l l c c c@{}}
\toprule
Category & Variant & Features / Parameters & Macro success & Difference \\
\midrule
\textbf{Headline model} & \textbf{3-layer MLP ($64\times64\times32$), no curriculum} & 47 / \num{19086} & {\boldmath$0.805 \pm 0.005$} & $+0.007$ \\
Ablation baseline & 3-layer MLP ($64\times64\times32$), 3-stage curriculum & 47 / \num{19086} & $0.798 \pm 0.025$ & -- \\
\midrule
Network size & Wider 2-layer MLP ($256\times256$) & 47 / \num{159758} & $0.804 \pm 0.019$ & $+0.006$ \\
 & Narrower 3-layer MLP ($64\times32\times32$) & 47 / \num{12878} & $0.786 \pm 0.019$ & $-0.012$ \\
 & Deeper 4-layer MLP ($64\times64\times32\times32$) & 47 / \num{21198} & $0.784 \pm 0.018$ & $-0.014$ \\
\midrule
Recurrent policy & Recurrent PPO ($\text{LSTM}(32)$, $64\times32$), no history & 22 / \num{16014} & $0.780 \pm 0.007$ & $-0.018$ \\
 & Recurrent PPO ($\text{LSTM}(32)$, $64\times32$), full observation & 47 / \num{19214} & $0.772 \pm 0.014$ & $-0.026$ \\
\midrule
Current frame & No standardized log features of current micrograph & 45 / \num{18830} & $0.800 \pm 0.015$ & $+0.002$ \\
 & No log change from initial micrograph & 45 / \num{18830} & $0.768 \pm 0.006$ & $-0.030$ \\
Sharpness features & Weakest-direction gradient energy $l_t$ only & 35 / \num{17550} & $0.735 \pm 0.011$ & $-0.063$ \\
 & Mid-frequency Fourier energy $s_t$ only & 35 / \num{17550} & $0.709 \pm 0.020$ & $-0.089$ \\
Neighbours \& history & 2-step trajectory history instead of 5-step & 32 / \num{17166} & $0.739 \pm 0.020$ & $-0.059$ \\
 & No visited immediate neighbours & 29 / \num{16782} & $0.717 \pm 0.012$ & $-0.081$ \\
 & No trajectory history & 22 / \num{15886} & $0.707 \pm 0.011$ & $-0.091$ \\
\midrule
Training regime & No synthetic interpolated volumes & 47 / \num{19086} & $0.782 \pm 0.019$ & $-0.016$ \\
 & No contrast scaling or Gaussian jitter augmentation & 47 / \num{19086} & $0.778 \pm 0.008$ & $-0.020$ \\
 & Clean real volumes only (no blending or augmentation) & 47 / \num{19086} & $0.771 \pm 0.020$ & $-0.027$ \\
\bottomrule
\end{tabular}
\end{table}

\clearpage
\section{Outcome, failure mode, and terminal position breakdown}
\label{si_outcomes}

\begin{table}[!htbp]
\centering
\footnotesize
\caption{\textbf{Full outcome and failure mode breakdown at the 50-step budget.} Macro-averaged fraction of held-out episodes across all 40 volumes (\num{25346} starting coordinates) ending in exact success at $(0,0,0)$, a wrong stop within 1 Manhattan step of the optimum, a wrong stop 2 or more steps away, non-termination at the 50-step cap, or stepping more than 2 lattice steps outside the volume boundary (out of bounds), together with mean steps used and mean Manhattan distance from the optimum over all failed episodes.}
\label{si_tab_outcomes}
\setlength{\tabcolsep}{4.0pt}
\begin{tabular}{@{}l c c c c c c c@{}}
\toprule
 & & \multicolumn{4}{c}{Failures at cap 50} & & Distance \\
\cmidrule(lr){3-6}
Method & Success & within 1 & $\ge 2$ steps & never stops & out of bounds & Steps & at failure \\
\midrule
Stop at start & 0.002 & 0.011 & 0.987 & 0.000 & 0.000 & 1.0 & 6.26 \\
Random sampling & 0.087 & 0.199 & 0.714 & 0.000 & 0.000 & 50.0 & 3.07 \\
\midrule
Fixed-step sweep~\citep{batten2000} & 0.374 & 0.092 & 0.531 & 0.000 & 0.003 & 30.0 & 4.36 \\
Greedy hill climbing & 0.708 & 0.045 & 0.157 & 0.083 & 0.006 & 37.6 & 2.36 \\
Quadratic line search & 0.788 & 0.099 & 0.081 & 0.016 & 0.016 & 28.0 & 5.52 \\
Nelder--Mead~\citep{rudnaya2011autofocus} & 0.372 & 0.115 & 0.311 & 0.025 & 0.177 & 28.6 & 5.17 \\
FFT-sector rule~\citep{ong1997robust} & 0.201 & 0.023 & 0.105 & 0.666 & 0.004 & 37.8 & 3.54 \\
MAPFoSt~\citep{binding2013mapfost} & 0.074 & 0.225 & 0.672 & 0.000 & 0.029 & 9.3 & 3.20 \\
BEACON (GP-BO)~\citep{pattison2025beacon} & 0.246 & 0.022 & 0.172 & 0.000 & 0.560 & 22.8 & 11.18 \\
GP regression (exploitation only) & 0.157 & 0.166 & 0.575 & 0.000 & 0.101 & 10.3 & 4.72 \\
\midrule
DeepFocus (focus-pair CNN)~\citep{schubert2024deepfocus} & 0.011 & 0.041 & 0.764 & 0.000 & 0.184 & 5.9 & 6.99 \\
Imitation (DAgger)~\citep{ross2011dagger} & 0.448 & 0.254 & 0.229 & 0.058 & 0.010 & 15.1 & 2.17 \\
Imitation (DAgger) + augmentation & 0.490 & 0.301 & 0.187 & 0.017 & 0.005 & 12.2 & 1.78 \\
\midrule
\textbf{RL agent (this work)} & {\boldmath$0.805 \pm 0.005$} & 0.073 & 0.040 & 0.075 & 0.006 & 22.6 & 2.48 \\
\bottomrule
\end{tabular}

\end{table}

\begin{table}[!htbp]
\centering
\footnotesize
\caption{\textbf{Terminal lattice position breakdown at the 50-step budget.} Macro-averaged fraction of held-out episodes across all 40 volumes (\num{25346} starting coordinates) finishing at Manhattan distance $d = 0$ (exact optimum), $d = 1$ step, cumulative $d \le 1$ step, $d = 2$ steps, or $d \ge 3$ steps from $(0,0,0)$ regardless of whether the method declared a stop or reached the 50-step cap, together with the fraction of episodes terminated for stepping more than 2 lattice steps outside the volume boundary (out of bounds). The disjoint distance columns ($0$, $1$, $2$, and $\ge 3$) together with out of bounds sum to $1.000$ (up to rounding). Because a method can reach the 50-step cap while already at $(0,0,0)$ without calling \STOP{}, the $d = 0$ column can be higher than the exact-stop success rate in \cref{tab:benchmark,si_tab_outcomes}.}
\label{si_tab_positions}
\setlength{\tabcolsep}{5.0pt}
\begin{tabular}{@{}l c c c c c c@{}}
\toprule
 & \multicolumn{5}{c}{Terminal Manhattan distance at cap 50} & Out of \\
\cmidrule(lr){2-6}
Method & $0$ (optimum) & $1$ step & $\le 1$ step & $2$ steps & $\ge 3$ steps & bounds \\
\midrule
Stop at start & 0.002 & 0.011 & 0.013 & 0.033 & 0.954 & 0.000 \\
Random sampling & 0.087 & 0.199 & 0.286 & 0.216 & 0.498 & 0.000 \\
\midrule
Fixed-step sweep~\citep{batten2000} & 0.374 & 0.092 & 0.466 & 0.071 & 0.460 & 0.003 \\
Greedy hill climbing & 0.761 & 0.063 & 0.825 & 0.043 & 0.126 & 0.006 \\
Quadratic line search & 0.797 & 0.100 & 0.897 & 0.025 & 0.062 & 0.016 \\
Nelder--Mead~\citep{rudnaya2011autofocus} & 0.375 & 0.121 & 0.496 & 0.060 & 0.267 & 0.177 \\
FFT-sector rule~\citep{ong1997robust} & 0.322 & 0.207 & 0.530 & 0.154 & 0.313 & 0.004 \\
MAPFoSt~\citep{binding2013mapfost} & 0.074 & 0.225 & 0.299 & 0.282 & 0.390 & 0.029 \\
BEACON (GP-BO)~\citep{pattison2025beacon} & 0.246 & 0.022 & 0.268 & 0.018 & 0.154 & 0.560 \\
GP regression (exploitation only) & 0.157 & 0.166 & 0.324 & 0.125 & 0.450 & 0.101 \\
\midrule
DeepFocus (focus-pair CNN)~\citep{schubert2024deepfocus} & 0.011 & 0.041 & 0.052 & 0.079 & 0.686 & 0.184 \\
Imitation (DAgger)~\citep{ross2011dagger} & 0.451 & 0.265 & 0.716 & 0.122 & 0.152 & 0.010 \\
Imitation (DAgger) + augmentation & 0.490 & 0.305 & 0.795 & 0.105 & 0.095 & 0.005 \\
\midrule
\textbf{RL agent (this work)} & {\boldmath$0.817 \pm 0.004$} & 0.093 & \textbf{0.909} & 0.026 & 0.059 & 0.006 \\
\bottomrule
\end{tabular}

\end{table}

\FloatBarrier
\paragraph{DeepFocus implementation note.} Examination of the released DeepFocus repository~\citep{schubert2024deepfocus} revealed an architectural discrepancy between the network described in the paper and the network implemented in the authors' training script. In the published description, the convolutional backbone outputs a flattened feature vector of \num{3500} values followed by three fully connected layers of 250, 50, and 3 units. In the released training script, additional pooling reduces the flattened convolutional output to 140 values, followed by a single 25-unit fully connected layer before the 3 aberration outputs. This benchmark uses the implementation faithful to the authors' released training script with minimal changes to fit \name{} and with the script's auxiliary score option turned off, yielding three outputs, a batch size of 8, and plain $L_1$ loss.

\clearpage
\section{Performance under strong initial stigmation}
\label{si_high_stig}

\clearpage
\section{Live SEM validation on unseen specimens}
\label{si_live_eval}

To verify real-world transfer beyond the 40-volume offline benchmark, the RL agent was evaluated live on the Hitachi SU7000 FE-SEM alongside imitation learning with augmentation (DAgger + augmentation), quadratic line search, and greedy hill climbing using electrodeposited Ni--Mo hydrogen evolution reaction (HER) catalysts on Ni foil substrates, a specimen system absent from \name{}.

\paragraph{Specimens and live testing protocol.}
Three Ni--Mo HER catalysts were prepared under distinct deposition conditions on Ni foil substrates and imaged across three 40-spot sessions (120 spots total). Run~1 was imaged across magnifications of 10--50\,k$\times$ at 5\,kV and 7.5\,mm working distance (WD) on a relatively flat region. Run~2 was imaged across magnifications of 20--80\,k$\times$ at 10\,kV and 6.0\,mm WD on a tilted foil, increasing defocus between spots. Run~3 was imaged across magnifications of 20--60\,k$\times$ at 2\,kV and 8.0\,mm WD on a relatively flat region.

Each session was designed to mimic routine spot-to-spot SEM imaging rather than apply synthetic focus offsets. After optical alignment, a rectangular region on the specimen was selected and an initial calibration spot was tuned manually. The SEM then stepped through 40 random locations at random magnifications within the session range, with consecutive spots spaced at least one-quarter of the region's diagonal apart so that each move sampled a new area of the specimen. Because focus and stigmation were inherited from the previously tuned spot, every test spot started with a realistic post-move aberration caused by local height variation, specimen tilt, and magnification change. Auto-brightness and contrast control (ABCC) was run once after stage settling to record the initial micrograph and once after tuning to record the automatically tuned micrograph. Immediately afterwards, the operator manually refined focus and stigmation to the best of their ability and recorded a human-tuned reference micrograph, which also set the optical state for the next stage move. The four methods were run in shuffled four-spot blocks (10 spots per method per session), so the operator did not know which method had just run.

Both learned policies (the RL agent and DAgger + augmentation) were trained on all 40 \name{} volumes. To ensure a fair comparison, all four methods differed only in how they chose each action, while all other parameters were held identical: a 50-step budget, a $388\times388$-pixel centre-cropped region of interest for sharpness extraction, magnification-scaled step sizes calibrated for the Hitachi SU7000, and wait times between moves for the live view to settle. On one spot in Run~2 (spot~36, greedy hill climbing), the manual refinement prompt was skipped, so the automatically tuned and reference micrographs were identical. This spot is excluded from the summary statistics ($n = 39$ in Run~2, $n = 119$ total), and including it does not change any ranking.

\paragraph{Evaluation.}
Each method was evaluated on tuning speed (steps taken, wall-clock time, and self-termination rate before the 50-step budget) and on image quality relative to the human-tuned reference using three metrics: Fourier ring correlation (FRC), human rating, and vision-language model (VLM) rating.

For FRC, initial and tuned micrographs were aligned to the reference by subpixel phase correlation to remove lateral shift. The FRC was computed across spatial frequencies and integrated to obtain the area under the curve (AUC), and the change from the initial to the tuned micrograph ($\Delta\text{FRC AUC}$) is reported.

For human rating, the SEM operator graded all 120 tuned micrographs blindly against their paired human-tuned references on a 1--5 scale, ignoring lateral field-of-view (FOV) shift, using the rubric: \textbf{5 (Perfect)}---focus sharpness and astigmatism correction match or exceed those of the human reference. \textbf{4 (Almost perfect)}---very slight defocus or barely noticeable residual astigmatism compared to the human reference. \textbf{3 (Degraded)}---clear defocus or noticeable directional astigmatism relative to the human reference, though major features remain visible. \textbf{2 (Quite degraded)}---substantial blur or strong astigmatism that noticeably obscures morphology relative to the human reference. \textbf{1 (Not usable)}---severely out of focus or severely astigmatic, leaving structure unreadable. All 120 pairs were graded twice in different random orders to check repeatability (within-1-point agreement 99.2\%, exact agreement 80.0\%).

As a second blinded check, Gemini-4-neon (high reasoning effort, default temperature) graded the same image pairs using the prompt and 1--5 rubric in \cref{si_tab_vlm_prompt}. Each image pair was evaluated five times independently to test stability (mean within-spot standard deviation $0.061$). To verify reliability, 20 human-tuned reference micrographs were also scored against themselves, and the VLM rated every identical pair 5. When mild augmentation (95\% random crop and shift, $\pm 2\%$ brightness and contrast jitter, and Gaussian noise with $\sigma = 4/255$) was applied to one image across 30 reference pairs, the VLM gave a mean rating of $4.913$. Across the test spots, VLM ratings closely correlated with human ratings (Pearson $r = 0.937$).

\begin{table}[!htbp]
\centering
\footnotesize
\caption{\textbf{Verbatim system instruction and prompt used for blinded VLM rating.} Each request passed two lossless greyscale PNG micrographs (\texttt{Image 1} and \texttt{Image 2}) to Gemini-4-neon (high reasoning effort, default temperature) with structured JSON output enforcing the field order \texttt{focus\_comparison}, \texttt{astigmatism\_comparison}, \texttt{reasoning}, and integer \texttt{score} (1--5).}
\label{si_tab_vlm_prompt}
\begin{tabular}{@{}p{0.97\linewidth}@{}}
\toprule
\textbf{System instruction} \\
\midrule
You are an expert scanning electron microscopy (SEM) physicist evaluating autofocus and autostigmation image quality. Compare Image 2 (Candidate Micrograph) strictly against Image 1 (Human Reference) for focus sharpness and astigmatism only. Ignore any lateral field-of-view shift, translation, or minor brightness/contrast offset between the two micrographs. Return valid JSON matching the requested schema, writing \texttt{focus\_comparison}, \texttt{astigmatism\_comparison}, and \texttt{reasoning} before the integer score. \\
\midrule
\textbf{User message} \\
\midrule
\texttt{Image 1 (Human Reference):} \textit{[reference PNG]} \\
\texttt{Image 2 (Candidate Micrograph):} \textit{[candidate PNG]} \\[4pt]
Evaluate Image 2 (Candidate Micrograph) relative to Image 1 (Human Reference) using the exact 1--5 quality rubric below.\\
Important rules:\\
-- Explicitly IGNORE lateral FOV shift / stage translation / edge cropping differences and minor brightness or contrast offsets.\\
-- Evaluate ONLY focus sharpness (fine-edge crispness, resolution of nanoscale detail) and astigmatism (absence of directional streaking or anisotropic blur).\\
-- Write your structured analysis (\texttt{focus\_comparison}, \texttt{astigmatism\_comparison}, \texttt{reasoning}) BEFORE choosing the integer \texttt{score}.\\[4pt]
1--5 Rubric:\\
5: Perfect --- focus sharpness and astigmatism correction matches or is better than Image 1 (Human Reference).\\
4: Almost perfect --- very slight defocus or barely noticeable residual astigmatism compared to Image 1.\\
3: Degraded --- clear defocus and/or noticeable directional astigmatism relative to Image 1, though major features remain visible.\\
2: Quite degraded --- substantial blur and/or strong astigmatism that noticeably obscures morphology relative to Image 1.\\
1: Not usable --- severely out of focus or severely astigmatic; structure is unreadable.\\[4pt]
Respond strictly as JSON with keys in order: \texttt{focus\_comparison} (string), \texttt{astigmatism\_comparison} (string), \texttt{reasoning} (string), \texttt{score} (integer 1--5). \\
\bottomrule
\end{tabular}
\end{table}

\begin{figure}[!htbp]
\centering
\includegraphics[width=0.96\linewidth]{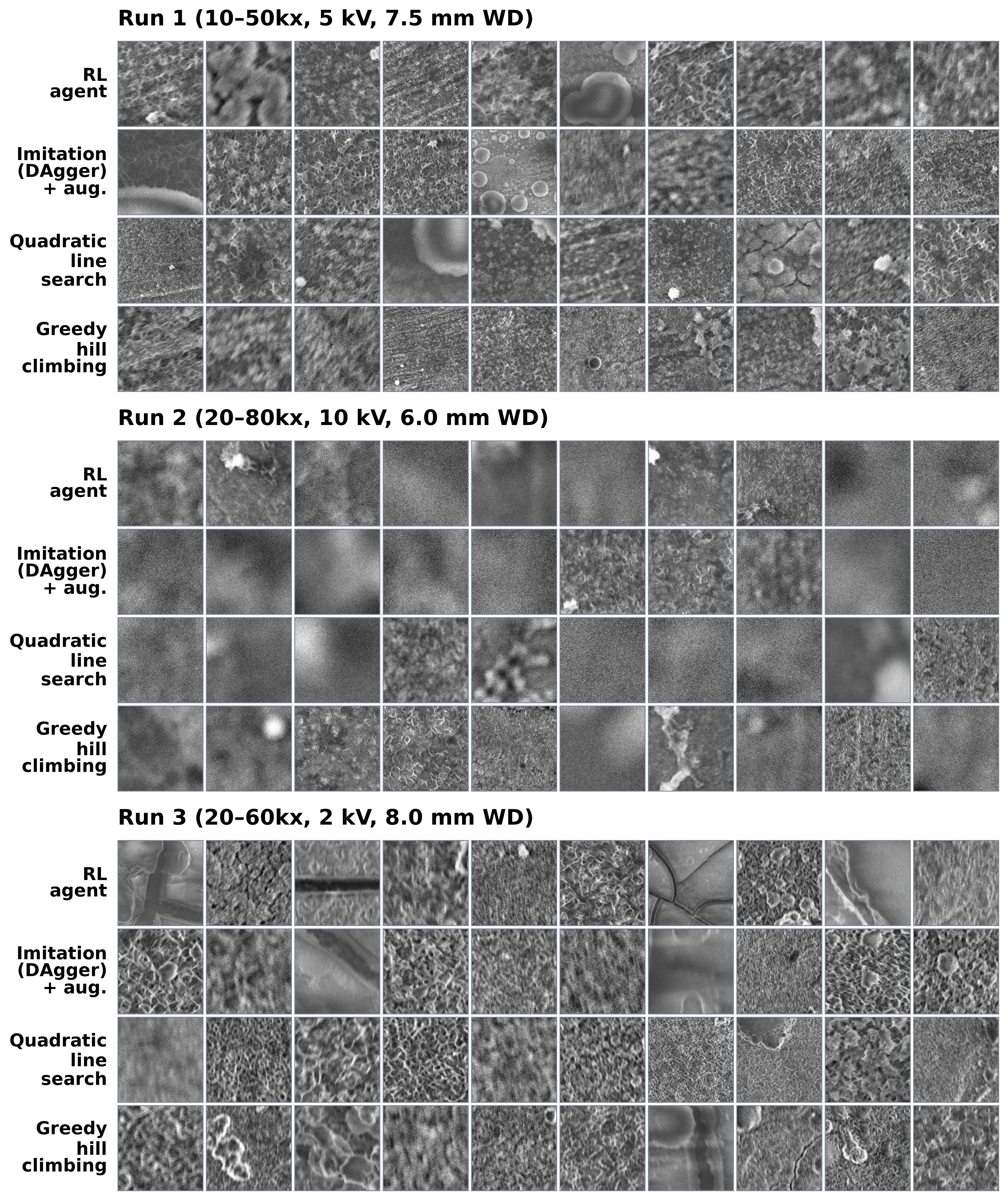}
\caption{\textbf{Raw 8-bit ($[0, 255]$) starting micrographs across all 120 live SEM test spots.} Each block shows one session (Runs~1--3), with one row per method and 10 spots in chronological order after stage movement and initial ABCC. Runs~1 and~3 retain recognizable catalyst morphology under moderate defocus, whereas Run~2 (tilted foil, 20--80\,k$\times$) shows severe defocus that leaves most starting frames featureless.}
\label{si_fig_live_starting_gallery}
\end{figure}

\paragraph{Results.}
All 120 starting micrographs are shown in \cref{si_fig_live_starting_gallery}. In Runs~1 and~3, surface features remained clearly visible after stage moves, with spots starting a median of 0.8 and 1.0 focus steps, respectively, from the human-tuned setting. In Run~2, the tilted foil at 20--80\,k$\times$ caused much larger defocus (median 8.0 focus steps, up to 53 steps), leaving most of the starting frames featureless.

\begin{figure}[!htbp]
\centering
\includegraphics[width=\linewidth]{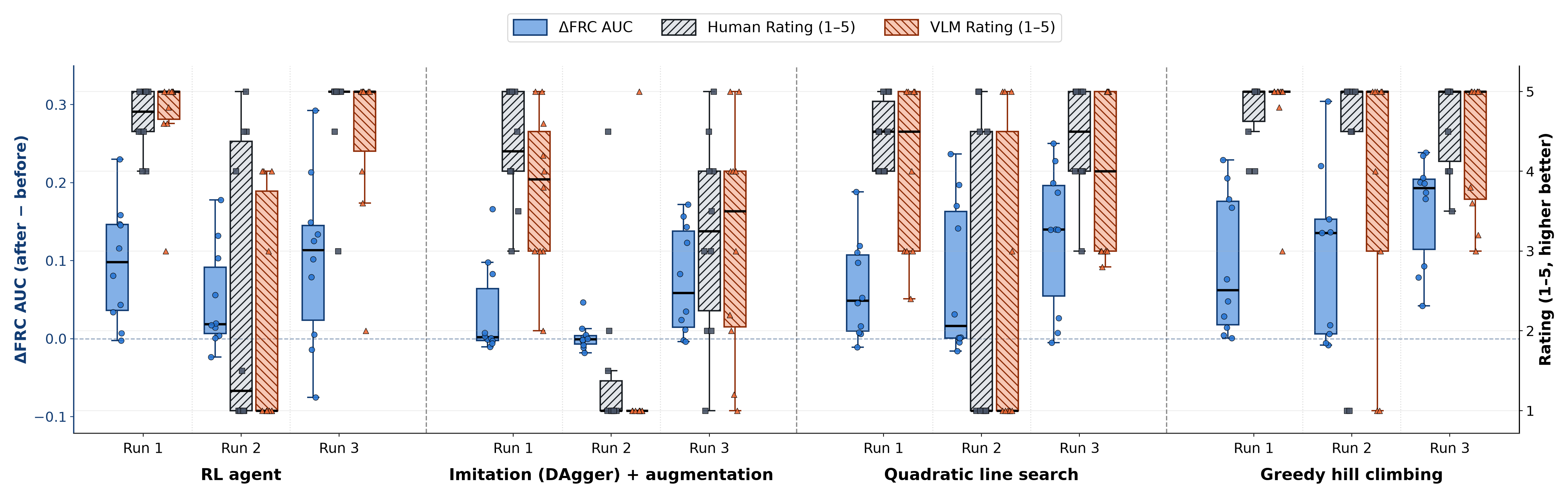}
\caption{\textbf{Live SEM performance distributions across sessions and methods.} Box-and-whisker distributions of registered $\Delta\text{FRC AUC}$, blinded two-pass human rating, and blinded five-repeat VLM rating across all test spots, with individual spots overlaid.}
\label{si_fig_live_3metric_box}
\end{figure}

Tuning outcomes are summarized in \cref{si_tab_live_eval} and \cref{si_fig_live_3metric_box}. In Runs~1 and~3, the RL agent achieves visual quality on par with greedy hill climbing (slightly lower in Run~1, highest on both human and VLM ratings in Run~3) while finishing much faster (25.3\,s vs.\ 51.9\,s in Run~1 and 25.5\,s vs.\ 36.3\,s in Run~3), because it avoids greedy hill climbing's six-neighbour sweeps and additional settling delays. In Runs~1 and~3, quadratic line search is fast and always stops before the 50-step budget but scores lower visually due to residual astigmatism. DAgger + augmentation stops early (8.0 and 9.0 steps on average in Runs~1 and~3) and scores lowest in every run. In Run~2, performance drops sharply for all methods when starting from featureless frames, and greedy hill climbing recovers sharp images most reliably because, unlike the learned policies, it is not constrained to a training defocus distribution and can keep stepping incrementally across large defocus offsets once any sharpness gradient appears. Because each live spot can be tested only once, random assignment also gave the four methods slightly different starting blur in Run~2 (\cref{si_fig_live_starting_gallery}), illustrating the noise of small unpaired live tests.

\begin{table}[!htbp]
\centering
\footnotesize
\caption{\textbf{Live SEM validation results by session and overall.} Mean $\pm$ standard error for blinded two-pass human rating (1--5), blinded five-repeat VLM rating (1--5), registered $\Delta\text{FRC AUC}$, tuning steps, and wall-clock time (s), together with the self-termination rate (stopping before the 50-step budget).}
\label{si_tab_live_eval}
\setlength{\tabcolsep}{3.5pt}
\begin{tabular}{@{}l l c c c c c c@{}}
\toprule
Session & Method & Human (1--5) & VLM (1--5) & $\Delta\text{FRC AUC}$ & Steps & Time (s) & Self-stop \\
\midrule
\multirow{4}{*}{\shortstack[l]{Run~1 ($n=40$)\\10--50\,k$\times$, 5\,kV}}
 & RL agent & $4.65 \pm 0.13$ & $4.70 \pm 0.20$ & $+0.096 \pm 0.024$ & $26.9 \pm 4.3$ & $25.3 \pm 3.8$ & 90\% \\
 & DAgger + aug. & $4.30 \pm 0.23$ & $3.76 \pm 0.31$ & $+0.034 \pm 0.019$ & $8.0 \pm 4.8$ & $8.3 \pm 5.0$ & 90\% \\
 & Quadratic line search & $4.45 \pm 0.14$ & $4.04 \pm 0.34$ & $+0.063 \pm 0.020$ & $17.9 \pm 2.1$ & $20.2 \pm 2.3$ & 100\% \\
 & Greedy hill climbing & $4.75 \pm 0.13$ & $4.78 \pm 0.20$ & $+0.095 \pm 0.029$ & $33.8 \pm 3.8$ & $51.9 \pm 6.4$ & 90\% \\
\midrule
\multirow{4}{*}{\shortstack[l]{Run~2 ($n=39$)\\20--80\,k$\times$, 10\,kV}}
 & RL agent & $2.45 \pm 0.56$ & $2.10 \pm 0.46$ & $+0.050 \pm 0.021$ & $44.8 \pm 2.6$ & $43.1 \pm 2.8$ & 40\% \\
 & DAgger + aug. & $1.50 \pm 0.35$ & $1.40 \pm 0.40$ & $+0.002 \pm 0.006$ & $21.8 \pm 6.4$ & $22.0 \pm 6.8$ & 70\% \\
 & Quadratic line search & $2.50 \pm 0.61$ & $2.40 \pm 0.60$ & $+0.076 \pm 0.031$ & $38.0 \pm 4.4$ & $40.9 \pm 4.9$ & 50\% \\
 & Greedy hill climbing & $4.00 \pm 0.57$ & $3.78 \pm 0.57$ & $+0.107 \pm 0.037$ & $33.8 \pm 4.1$ & $51.6 \pm 6.6$ & 78\% \\
\midrule
\multirow{4}{*}{\shortstack[l]{Run~3 ($n=40$)\\20--60\,k$\times$, 2\,kV}}
 & RL agent & $4.75 \pm 0.20$ & $4.46 \pm 0.32$ & $+0.101 \pm 0.035$ & $26.7 \pm 4.5$ & $25.5 \pm 4.5$ & 80\% \\
 & DAgger + aug. & $3.20 \pm 0.40$ & $3.14 \pm 0.47$ & $+0.074 \pm 0.022$ & $9.0 \pm 4.9$ & $9.3 \pm 5.2$ & 90\% \\
 & Quadratic line search & $4.40 \pm 0.22$ & $3.98 \pm 0.34$ & $+0.131 \pm 0.029$ & $20.6 \pm 3.3$ & $23.0 \pm 3.4$ & 100\% \\
 & Greedy hill climbing & $4.60 \pm 0.18$ & $4.36 \pm 0.27$ & $+0.166 \pm 0.022$ & $24.0 \pm 2.2$ & $36.3 \pm 3.2$ & 100\% \\
\midrule
\multirow{4}{*}{\shortstack[l]{All runs\\($n=119$)}}
 & RL agent & $3.95 \pm 0.28$ & $3.75 \pm 0.29$ & $+0.082 \pm 0.016$ & $32.8 \pm 2.7$ & $31.3 \pm 2.6$ & 70\% \\
 & DAgger + aug. & $3.00 \pm 0.28$ & $2.77 \pm 0.29$ & $+0.037 \pm 0.011$ & $12.9 \pm 3.2$ & $13.2 \pm 3.4$ & 83\% \\
 & Quadratic line search & $3.78 \pm 0.27$ & $3.47 \pm 0.29$ & $+0.090 \pm 0.016$ & $25.5 \pm 2.5$ & $28.0 \pm 2.7$ & 83\% \\
 & Greedy hill climbing & $4.47 \pm 0.20$ & $4.32 \pm 0.22$ & $+0.123 \pm 0.017$ & $30.4 \pm 2.1$ & $46.4 \pm 3.4$ & 90\% \\
\bottomrule
\end{tabular}
\end{table}

\clearpage
\section{Leave-one-session-out cross-validation}
\label{si_loso}

\begin{table}[!htbp]
\centering
\small
\caption{\textbf{Leave-one-session-out cross-validation of the RL agent.} Macro exact-optimum success rate across the held-out volumes of each acquisition session at step budgets of 50 and 25 (mean $\pm$ standard deviation across 3 training seeds per fold, 21 trained models), together with the mean number of steps used at the 50-step budget. In each fold, all volumes acquired on that session date are held out while feature standardization, synthetic volume interpolation, and policy training are restricted exclusively to the remaining six sessions. The bottom row reports the unweighted fold average (session macro) across the seven held-out sessions.}
\label{si_tab_loso}
\setlength{\tabcolsep}{7.0pt}
\begin{tabular}{@{}l c c c c@{}}
\toprule
 & & \multicolumn{2}{c}{Success} & \\
\cmidrule(lr){3-4}
Held-out session & Volumes & cap 50 & cap 25 & Steps \\
\midrule
2026-03-29 & 7 & $0.863 \pm 0.046$ & $0.791 \pm 0.014$ & 20.9 \\
2026-04-03 & 6 & $0.640 \pm 0.096$ & $0.510 \pm 0.089$ & 27.9 \\
2026-08-24 & 2 & $0.547 \pm 0.063$ & $0.414 \pm 0.015$ & 27.4 \\
2026-08-27 & 2 & $0.747 \pm 0.073$ & $0.527 \pm 0.060$ & 26.0 \\
2026-10-08 & 7 & $0.701 \pm 0.040$ & $0.588 \pm 0.034$ & 23.5 \\
2026-10-29 & 7 & $0.901 \pm 0.010$ & $0.711 \pm 0.029$ & 22.6 \\
2026-10-31 & 9 & $0.713 \pm 0.019$ & $0.615 \pm 0.025$ & 22.5 \\
\midrule
\textbf{Fold average} & -- & {\boldmath$0.730 \pm 0.023$} & {\boldmath$0.594 \pm 0.012$} & 24.4 \\
\bottomrule
\end{tabular}
\end{table}

\end{document}